\documentclass[conference,10pt]{IEEEtran}
\IEEEoverridecommandlockouts
\usepackage[T1]{fontenc}
\usepackage[utf8]{inputenc}
\usepackage{newtxtt} %
\usepackage{cite}
\usepackage{balance}
\usepackage{amsmath,amssymb}
\usepackage{graphicx}
\usepackage{xcolor}
\usepackage{booktabs}
\usepackage{siunitx}
\usepackage{tikz}
\usetikzlibrary{positioning,arrows.meta,calc}
\usepackage{listings}
\lstdefinestyle{code}{language=C, frame=tb, framesep=1mm, captionpos=b, numbers=left, numberstyle=\scriptsize\color{black!55}, numbersep=-4mm,
	xleftmargin=0mm, backgroundcolor=\color{black!4}, keywordstyle=\bfseries, morekeywords={UNTIL,PAUSE}, commentstyle=\itshape\color{black!60}, showstringspaces=false}
\newcommand{\shotwidth}{0.435\textwidth}
\newcommand{\shotgap}{\hspace{6mm}}
\usepackage[hidelinks]{hyperref}
\newcommand{\addr}[1]{\texttt{\$#1}}
\newcommand{\code}[1]{\texttt{#1}}
\mathchardef\UrlBigBreakPenalty=10000
\expandafter\def\expandafter\UrlBreaks\expandafter{\UrlBreaks\do\-}
\newcommand{\basMsLines}{6955}
\newcommand{\basAdded}{691}
\newcommand{\basRemoved}{59}
\newcommand{\basBytes}{9456}
\newcommand{\basMsSame}{7887}
\newcommand{\basMsDiff}{15}
\newcommand{\basOwnSame}{982}
\newcommand{\basOwnDiff}{437}
\newcommand{\basPad}{135}
\newcommand{\basTexts}{466}
\newcommand{\basAsm}{354}
\newcommand{\kerC}{2309}
\newcommand{\kerAsm}{466}
\newcommand{\kerBytes}{826}
\newcommand{\kerFunctions}{110}
\newcommand{\kerCode}{402}
\newcommand{\kerTables}{424}
\newcommand{\kerJump}{39}
\newcommand{\kerVars}{103}
\newcommand{\mcCompiler}{6008}
\newcommand{\mcFuzz}{800}
\newcommand{\mcBytes}{6900}
\newcommand{\mcCode}{6476}
\newcommand{\mcTooLong}{1056}
\newcommand{\mcPortKernal}{1765}
\newcommand{\mcPortDos}{1084}
\newcommand{\mcFree}{78}
\newcommand{\mcMemory}{24}
\newcommand{\mcEqual}{599}
\newcommand{\mcRuns}{51}
\newcommand{\mcData}{124}
\newcommand{\mcBasFixed}{304}
\newcommand{\mcDosBytes}{16234}
\newcommand{\mcDosFree}{150}
\newcommand{\mcDosEqual}{584}
\newcommand{\mcDosRuns}{55}
\newcommand{\mcDosData}{111}
\newcommand{\mcDosRandom}{42807}
\newcommand{\firstEqual}{1277}
\newcommand{\dosC}{2557}
\newcommand{\dosBytes}{164}
\newcommand{\dosCalls}{30}
\newcommand{\cmpBasFixed}{386}
\newcommand{\cmpBasRandom}{6000}
\newcommand{\cmpTape}{270}
\newcommand{\cmpDosFixed}{1711}
\newcommand{\cmpDosRandom}{42807}
\newcommand{\spGetinO}{24}
\newcommand{\spGetinC}{0.46}
\newcommand{\spGetinT}{4.21}
\newcommand{\spScanO}{1449}
\newcommand{\spScanC}{0.01}
\newcommand{\spScanT}{1.08}
\newcommand{\spIrqO}{212}
\newcommand{\spIrqC}{0.34}
\newcommand{\spIrqT}{1.02}
\newcommand{\spLetterO}{272}
\newcommand{\spLetterC}{1.25}
\newcommand{\spLetterT}{1.22}
\newcommand{\spDelO}{1348}
\newcommand{\spDelC}{2.18}
\newcommand{\spDelT}{1.99}
\newcommand{\spScrollO}{31686}
\newcommand{\spScrollC}{1.00}
\newcommand{\spScrollT}{1.17}
\newcommand{\spClearO}{37689}
\newcommand{\spClearC}{1.01}
\newcommand{\spClearT}{1.59}
\newcommand{\spBmO}{163.2}
\newcommand{\spBmC}{0.99}
\newcommand{\spBmT}{1.00}
\newcommand{\spNumO}{13.1}
\newcommand{\spNumC}{0.96}
\newcommand{\spNumT}{1.14}
\newcommand{\spLoadO}{32.1}
\newcommand{\spLoadC}{0.95}
\newcommand{\spLoadT}{1.10}
\newcommand{\spSaveO}{37.3}
\newcommand{\spSaveC}{1.00}
\newcommand{\spSaveT}{1.31}
\newcommand{\spCharMin}{184}
\newcommand{\spCharMax}{348}
\newcommand{\spFunctions}{37}
\newcommand{\spCpiO}{3.26}
\newcommand{\spCpiT}{3.45}
\newcommand{\spSaveByte}{450}
\newcommand{\spOps}{1.32}
\newcommand{\spLoadGain}{5}
\newcommand{\seenKernal}{914}
\newcommand{\seenBasic}{107}
\newcommand{\seenShare}{29}
\newcommand{\unseenShare}{37}
\newcommand{\unseenEqual}{82}
\newcommand{\geosO}{35}
\newcommand{\geosC}{33}
\newcommand{\geosT}{63}
\hypersetup{pdftitle={An Emulator Without Proprietary ROMs: Rebuilding the Firmware of the Commodore 64}, pdfauthor={Stephan M. Günther}}

\begin{document}

\title{An Emulator Without Proprietary ROMs:\\Rebuilding the Firmware of the Commodore~64}

\author{%
	\IEEEauthorblockN{Stephan M. G\"unther}
	\IEEEauthorblockA{%
		Chair of Distributed Systems and Security, Department of Computer Engineering\\
		School of Computation, Information and Technology, Technical University of Munich (TUM)\\
		Garching bei M\"unchen, Germany\\
		Email: guenther@tum.de}
}

\maketitle
\thispagestyle{plain}
\pagestyle{plain}

\begin{abstract}
Every emulator needs the firmware of the computer that it imitates.
For modern PCs, open-source firmware exists.
For old systems, users are left on their own: the firmware is still protected by copyright, so they usually have to find the ROM files themselves.
For the Commodore~64, this concerns a BASIC interpreter, the operating system KERNAL, a character set, and the disk operating system (DOS) inside the floppy drive.

This paper describes how all four were replaced in an existing emulator, which now runs without any of the original files.
BASIC is built from Microsoft's source code of 1978, which was released under the MIT license in 2025.
The KERNAL and the DOS are C functions of the emulator.
Programs still find the known addresses in ROM, where an opcode that would stop a real processor calls the function.
We compare the replacement with the original from outside: the same input has to give the same screen, memory, and disk.
All 386 fixed and 6,000 random BASIC lines give the same results, and so do all 1,711 fixed and more than 42,000 random operations of the floppy drive, which avoid known errors of the original.
Twenty-eight games and the operating system GEOS run.

The code was written by an AI assistant under the author's direction.
Its first KERNAL, in assembly language, was discarded, because 35\,\% of the code lay in byte sequences that also occur in the original.
The assistant had not read most of these routines during the project, so its training data is a likely source.
In the final version, the ROM holds only 400 bytes of code, which call the C functions.
For a fair comparison, our own C compiler translated the KERNAL and the DOS into 6502 code.
Both fit into their ROMs and pass the tests that apply to them.
In the KERNAL, 9\,\% of the code lies in sequences that also occur in the original, in the DOS 4\,\%.
\end{abstract}
\section{Introduction}
\label{sec:introduction}

Emulators keep old software usable.
They are an accepted way to preserve programs, games, and documents whose hardware disappears~\cite{rosenthal2015}.
Most emulators, however, are not complete.
They imitate the hardware, but they need the original firmware, which was stored in read-only memory (ROM).
This firmware is a program like any other, and its copyright lasts for decades.
The distribution of ROM files is therefore a legal problem of its own~\cite{farrand2012}.
In practice, the author of an emulator leaves the problem to the users: they have to provide the files.
Of course, the original ROMs should be preserved as well, at any cost.
But their copyright should not keep us from using old software.

The Commodore~64 (C64) of 1982 is a typical case.
Without its ROMs, an emulator of the C64 shows an empty screen.
Even a game that never calls the operating system after its start has to be loaded first, and loading is a task of the firmware.

As a student, the author wrote an emulator of the C64 in Java.
It ran BASIC, but only with the original ROMs.
This paper describes how we removed this dependency from our current emulator, moepC64.
It works cycle by cycle and runs on current Apple Silicon devices such as Macs and iPhones.
Our goal is twofold.
If the original ROMs are available, the emulator supports them.
If they are not, it runs the same programs without them, and no program has to be changed.
We replaced four parts: the BASIC interpreter, the operating system KERNAL, the character set, and the disk operating system (DOS) of the 1541 floppy drive, which is a computer of its own.
The code was written by an AI assistant under the author's direction, and Section~\ref{sec:ai} examines its origin.

The contributions of this paper are as follows.
\begin{itemize}
	\item[\textbf{C1}] We describe a design in which the ROM contains only addresses that programs know, while the functions behind them are part of the emulator (Section~\ref{sec:design}).
		It also covers functions that have to wait and functions that run inside the emulated floppy drive.
	\item[\textbf{C2}] We show how source code of 1978 for a different computer becomes a BASIC that is compatible with the C64, and we give the origin of every byte (Sections~\ref{sec:basic} and~\ref{sec:similarity}).
	\item[\textbf{C3}] We compare all parts with the originals by running both with the same input, and we list the known differences (Sections~\ref{sec:behavior} and~\ref{sec:differences}).
	\item[\textbf{C4}] We present a C compiler for the 6502 that turns such functions into normal ROMs for the computer and the floppy drive.
		We use the result to estimate how much similarity to the original the interface alone causes (Sections~\ref{sec:compiler} and~\ref{sec:machine}).
	\item[\textbf{C5}] We list undocumented properties of the firmware that existing programs rely on (Section~\ref{sec:lessons}).
	\item[\textbf{C6}] We report our experience with a language model as the programmer, including a first version that had to be discarded (Section~\ref{sec:ai}).
\end{itemize}
\section{Background and Related Work}
\label{sec:background}

This section introduces the firmware of the C64 and earlier work on the replacement of firmware.
It also introduces the two methods that we use to check our result.

\subsection{The Firmware of the C64}

The C64 has a processor of the 6502 family and \SI{64}{\kilo\byte} of memory.
Three ROMs lie over parts of this memory and can be switched off by programs.
Table~\ref{tab:parts} lists them together with the ROM of the floppy drive.
The KERNAL is the operating system.
It handles the screen, the keyboard, the interrupts, files, and the serial bus to the floppy drive.
The BASIC interpreter is also the command line of the computer.
The 1541 floppy drive has a 6502 of its own, \SI{2}{\kilo\byte} of memory, and a DOS in ROM.
It is connected by a slow serial bus and executes commands on its own.

\begin{table}
	\centering
	\caption{Firmware of the C64 and its replacement}
	\label{tab:parts}
	\begin{tabular}{@{}lll@{}}
		\toprule
		\textbf{Part} & \textbf{Original} & \textbf{Replacement} \\
		\midrule
		BASIC & \SI{8}{\kilo\byte} and start & Microsoft's source of 1978 \\
		      & of KERNAL ROM & (\num{\basMsLines} lines), \num{\basAdded} new lines \\
		KERNAL & rest of \SI{8}{\kilo\byte} & \num{\kerC} lines of C, \\
		       & & \num{\kerAsm} lines of assembly \\
		Characters & \SI{4}{\kilo\byte} & own drawings \\
		DOS (1541) & \SI{16}{\kilo\byte} & \num{\dosC} lines of C \\
		\bottomrule
	\end{tabular}
\end{table}

Programs use the firmware in three ways.
The official one is a jump table with \num{\kerJump} entries at the end of the KERNAL ROM.
Its addresses are the same on several Commodore computers.
In addition, some addresses in memory hold vectors, that is, pointers to functions of the KERNAL.
Programs change these vectors in order to add functions of their own.
The third way is not official: programs jump directly into the ROM.
Books of that time documented almost every routine of the ROMs together with its address~\cite{leemon1984,angerhausen1984}, so this was common.

\subsection{Replacement of Firmware}

For PCs, open replacements of the BIOS are well established.
Agnew et~al.\ combined LinuxBIOS with parts of the Bochs emulator and were able to boot common operating systems~\cite{agnew2003}.
C-BIOS replaces the BIOS of MSX home computers and was written from scratch~\cite{cbios}.
AROS is a free operating system that aims to be compatible with that of the Amiga~\cite{aros}.
EmuTOS replaces the operating system of the Atari~ST.
Parts of it come from old source code of Digital Research that was released later~\cite{emutos}, as our BASIC comes from code of Microsoft.

For the C64, the Open ROMs project of the MEGA65 community develops free ROMs in assembly language~\cite{openroms}.
They are meant for real hardware as well.
Their authors write the routines from secondary sources, without looking at the original~\cite{gardnerstephen2019}.
A tool of the project searches for sequences of more than two bytes that also occur in the original ROMs, and every match has to be explained~\cite{openroms}.
We did not use any code of this project, and the assistant did not open it during our work.
Our approach differs in two points.
First, we do not claim that our code was written without knowledge of the original (Section~\ref{sec:ai}).
Second, we only target our emulator.
Therefore, the functions do not have to be 6502 code, and they do not have to fit into the ROM.
The C functions can be translated into 6502 code nevertheless, as Section~\ref{sec:machine} shows.

Many emulators of game consoles replace the firmware with functions of the emulator, which is known as high-level emulation.
The C64 emulator VICE can do this for some routines of the KERNAL, for example to serve files directly~\cite{vicemanual}.
These functions are an addition to the original ROMs, and they are switched off by default for better compatibility.
We use the same idea for the whole KERNAL and DOS, but we keep the addresses, the variables in memory, and the signals on the bus, because programs of the C64 use all of them.

\subsection{Checking a Replacement}

Differential testing runs two implementations with the same input and compares the output~\cite{mckeeman1998}.
It needs no description of the correct behavior.
Yang et~al.\ used it with random programs to find several hundred errors in C compilers~\cite{yang2011}.
Martignoni et~al.\ compared emulated processors with real ones in the same way~\cite{martignoni2009}.
Our case is favorable because there is exactly one reference: the original ROM.

A replacement should also not be a copy.
This question is not new for code from language models.
Such models can reproduce parts of their training data word for word~\cite{carlini2022}.
A model can also reproduce the logic of a known function without a similar text~\cite{meeus2026}.
We measure the first effect in Section~\ref{sec:similarity} and discuss the second one in Section~\ref{sec:ai}.
\section{Design}
\label{sec:design}

This section describes how the four parts were replaced.
The basic decision is the same for the KERNAL and the DOS: programs find the known addresses in ROM, but the work is done by functions of the emulator.
BASIC is different, because free source code exists for it.
The last part of the section describes how the C functions become 6502 code.

\subsection{What Has to Stay in Place}
\label{sec:interface}

Programs use much more than the official jump table, as Section~\ref{sec:background} explained.
Table~\ref{tab:interface} lists what we kept at its original address.

\begin{table}
	\centering
	\caption{Interface of the firmware that is kept at its original addresses}
	\label{tab:interface}
	\begin{tabular}{@{}lll@{}}
		\toprule
		\textbf{Part} & \textbf{Interface} & \textbf{Addresses} \\
		\midrule
		KERNAL & jump table, \num{\kerJump} entries & \addr{FF81}--\addr{FFF5} \\
		       & over 100 entry points & \addr{E500}--\addr{FF5B} \\
		       & 16 vectors in RAM & \addr{0314}--\addr{0333} \\
		       & \num{\kerVars} variables and vectors & \addr{0090}--\addr{0332} \\
		\midrule
		BASIC & routines and tables & \addr{A000}--\addr{BFFF}, \\
		      & & \addr{E000}--\addr{E4D3} \\
		      & 6 vectors in RAM & \addr{0300}--\addr{030B} \\
		\midrule
		DOS & \num{\dosCalls} entry points & \addr{C100}--\addr{FE00} \\
		    & queue of jobs & \addr{0000}--\addr{0005} \\
		    & track and sector of each job & \addr{0006}--\addr{0011} \\
		    & buffers for blocks & \addr{0300}--\addr{07FF} \\
		\bottomrule
	\end{tabular}
\end{table}

Programs change the vectors in order to insert their own code, for example into the interrupt or into the command LOAD.
The firmware therefore has to use each vector itself on every call, even if its own function is the target.

\subsection{Calls From the ROM Into the Emulator}
\label{sec:trap}

\begin{figure}
	\centering
	\begin{tikzpicture}[
		font=\footnotesize,
		box/.style={draw, align=left, text width=54mm, inner sep=3pt},
		lab/.style={align=right, text width=17mm, font=\footnotesize\itshape},
		arr/.style={-{Stealth[length=2mm]}, thick},
		node distance=4.5mm]
		\node[box] (prog) {\code{LDA \#65}\\ \code{JSR \$FFD2}};
		\node[box, below=of prog] (table) {\addr{FFD2}:~~\code{JMP (\$0326)}};
		\node[box, below=of table] (vector) {\addr{0326}:~~address \addr{F1CA}, may be changed};
		\node[box, below=of vector, fill=black!6] (entry) {\addr{F1CA}:~~opcode \addr{02}, number \addr{46}\\ \addr{F1CC}:~~\code{RTS}};
		\node[box, below=of entry, fill=black!14] (c) {C function: prints the character in A, sets registers, memory, and times};
		\draw[arr] (prog) -- (table);
		\draw[arr] (table) -- (vector);
		\draw[arr] (vector) -- (entry);
		\draw[arr] (entry) -- (c);
		\draw[arr] (c.east) -- ++(4mm,0) |- ($(entry.south east)!0.3!(entry.north east)$);
		\node[lab, left=1mm of prog] {program};
		\node[lab, left=1mm of table] {jump table in ROM};
		\node[lab, left=1mm of vector] {vector in memory};
		\node[lab, left=1mm of entry] {our ROM};
		\node[lab, left=1mm of c] {emulator};
	\end{tikzpicture}
	\caption{Path of a call. The program prints the letter~A with the KERNAL function CHROUT. Only the last step leaves the emulated computer.}
	\label{fig:call}
\end{figure}
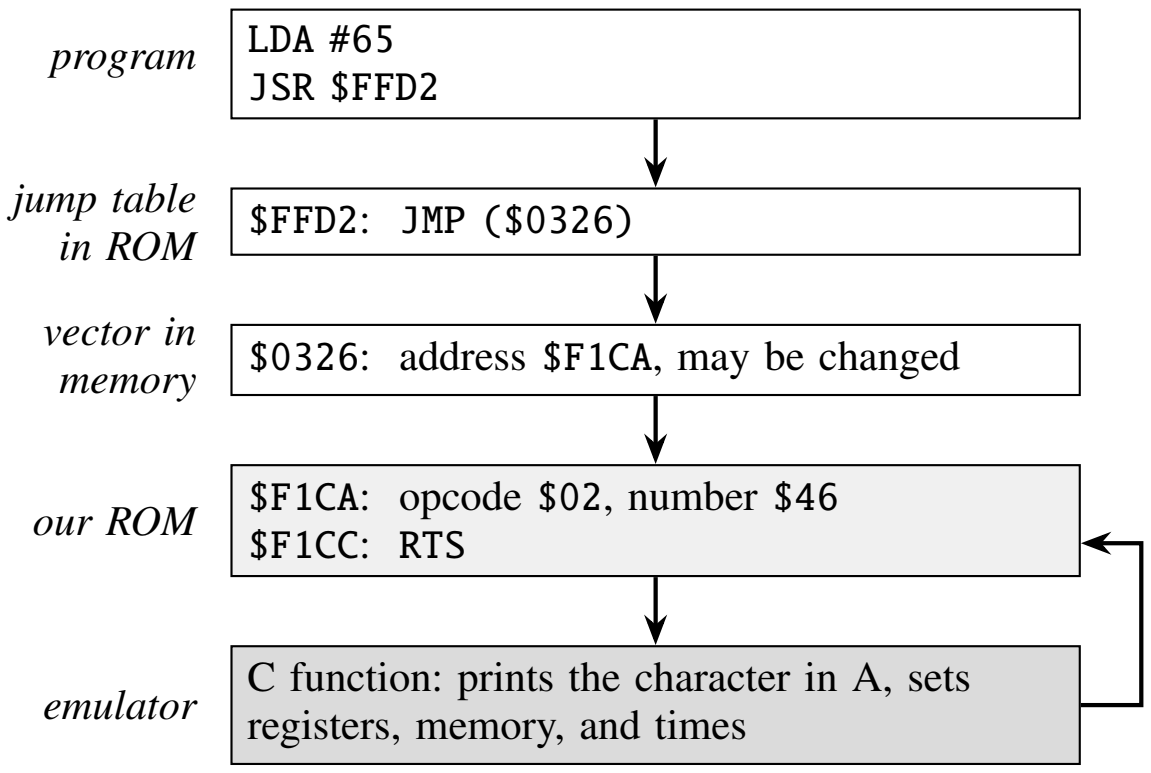

The 6502 has 256 possible opcodes, but only 151 of them are documented.
Twelve of the others stop the processor until the next reset.
Programs do not execute them on purpose, so we use one of them, opcode \addr{02}, for our calls.
In our ROM, it is followed by one byte, which is the number of a function.
When the emulated processor is about to execute this opcode, the emulator calls the C function with that number instead.
Fig.~\ref{fig:call} shows the whole path for one call.

The emulator accepts the opcode only under two conditions.
First, the ROM image must be ours, which the emulator recognizes by a signature.
Original ROMs therefore still work.
Second, the memory that the processor sees at this address must have the same content as our ROM.
This is also true for a copy: some programs copy the ROM into the RAM at the same addresses, change a few bytes, and switch the ROM off.

A C function has access to the whole computer.
It reads its arguments from the registers and from the variables that the original uses, and it writes its results to the same places.
In total, there are \num{\kerFunctions} functions.
Their entry points, the jump table, the vectors, and the tables together take \num{\kerBytes} bytes of the ROM.
The rest is filled with the opcode for a return, so a jump to an unknown address does as little harm as possible.

\subsection{Functions That Wait}
\label{sec:waiting}

From the point of view of the emulated computer, a normal C function runs in zero time.
There are two exceptions.

First, some functions have to wait for an event.
An example is the transfer of a byte to the floppy drive: the drive answers after some time, and meanwhile the picture is drawn and interrupts occur.
Such a function returns the value \code{WAIT} instead of waiting.
In the ROM, an opcode without effect (NOP) precedes its call.
The emulator sets the processor back to the NOP, so the computer runs in a short loop, handles its interrupts, and calls the function again.
The function then has to continue where it stopped.
We use the technique of protothreads~\cite{dunkels2006}: a \code{switch} statement jumps to the line that was stored at the last return.
Listing~\ref{lst:code} shows a part of the function that sends a byte.

\begin{lstlisting}[style=code, float, label=lst:code, caption={Part of the function that sends a byte over the serial bus (slightly shortened). \code{UNTIL} waits for a condition and \code{PAUSE} for a number of clock cycles. In both, the emulated computer continues to run. The emulated computer is \code{m}, the state of the function \code{k}, and the byte \code{V(BSOUR)}.}]
    UNTIL(data_free(m));    /* drive is ready */
    PAUSE(45);
    pull(m, CLK);
    for (k->bit = 0; k->bit < 8; k->bit++) {
        if (!(V(BSOUR) >> k->bit & 1))
            pull(m, DATA);
        PAUSE(70);
        let_go(m, CLK);
        PAUSE(30);
        pull(m, CLK);
        let_go(m, DATA);
    }
\end{lstlisting}

Second, some functions need no event but took a noticeable time on the original.
If printing a character took no time, text would appear at once, and a program with a delay made of print statements would run too fast.
These functions state how many cycles they take, and the return to the program is delayed by that time.
The values are only approximate.
Section~\ref{sec:speed} compares them with the original.

One function is exact.
On every interrupt, the KERNAL saves the registers and then jumps to the program's handler through a vector.
Many programs change the colors of the picture at a certain position on the screen, so their handler has to start in the right cycle.
The path from the interrupt to the vector therefore takes as many cycles as on the original.

\subsection{KERNAL}
\label{sec:kernal}

The KERNAL covers the jump table, the vectors, and the entry points that are known from the literature.
It keeps the variables of the original at their addresses, for example the position of the cursor and the number of keys in the keyboard buffer.
Programs read and write them directly.
The screen editor is the largest part.
On the C64, a program line is entered by moving the cursor onto any text on the screen and pressing RETURN.
A line may have up to 80 characters although a row has only 40, so the editor has to know which rows belong together.

The serial bus works at the level of its signals.
The functions switch the lines of the bus with the right pauses, so they work together with the emulated floppy drive and its original DOS as well as with ours.

The serial interface RS-232 connects modems, printers, and other computers.
The C64 has no chip for this purpose, so the KERNAL has to send and to measure every single bit.
A timer causes an interrupt for each of them, and our functions put the next bit on the line or read it.
Two buffers hold the bytes in both directions.

\subsection{Tape Recorder}
\label{sec:tape}

Before floppy drives became affordable, programs were stored on audio cassettes.
The recorder is a simple device with a motor and a head.
The signal on the tape is therefore made and read by the KERNAL alone.

The signal consists of pulses with three lengths, about 380, 520, and 680 clock cycles.
Two pulses are one bit: a short pulse followed by a medium one is~0, and the opposite order is~1.
A byte consists of a mark, eight bits, and a parity bit, which detects a single wrong bit.
A block of data ends with a checksum, the exclusive or of all its bytes.
The KERNAL writes every block twice, so an error in the first copy can be corrected with the second one.
The parity bits show which bytes are wrong, and the checksum shows whether the corrected block is right.

In our emulator, a tape is a list of the times between two pulses.
The function that reads a byte belongs to the functions that wait (Section~\ref{sec:waiting}): it returns after each pulse and continues with the next one.
Real recorders do not run at the same speed.
Therefore, the function first measures the short pulses at the beginning of a block and derives the limits between the three lengths from them.
So far, only our test programs use the tape and RS-232. The user interface of the emulator does not offer them yet.

\subsection{BASIC}
\label{sec:basic}

The BASIC of the C64 was written by Microsoft and licensed by Commodore.
In September 2025, Microsoft published the source code of version~1.1 for the 6502 under the MIT license~\cite{hanselman2025,msbasic}.
The source supports several computers, among them the Commodore PET of 1977, but not the C64.

It was written for the assembler MACRO-10 of a PDP-10, a mainframe of that time.
We therefore wrote a small assembler for this format, with \num{\basAsm} lines of Python.
It knows only the features that this source uses, such as conditions, macros, and octal numbers.

The changes for the C64 are \num{\basAdded} new and \num{\basRemoved} removed lines.
Most of them belong to one of four groups:
\begin{itemize}
	\item the connection to the KERNAL, with the commands LOAD, SAVE, VERIFY, OPEN, CLOSE, and SYS,
	\item the start of BASIC and its messages,
	\item the variables for the clock (TI and TI\$) and the status of files (ST),
	\item a special character for the number~$\pi$.
\end{itemize}

\begin{figure*}
	\centering
	\includegraphics[width=\shotwidth]{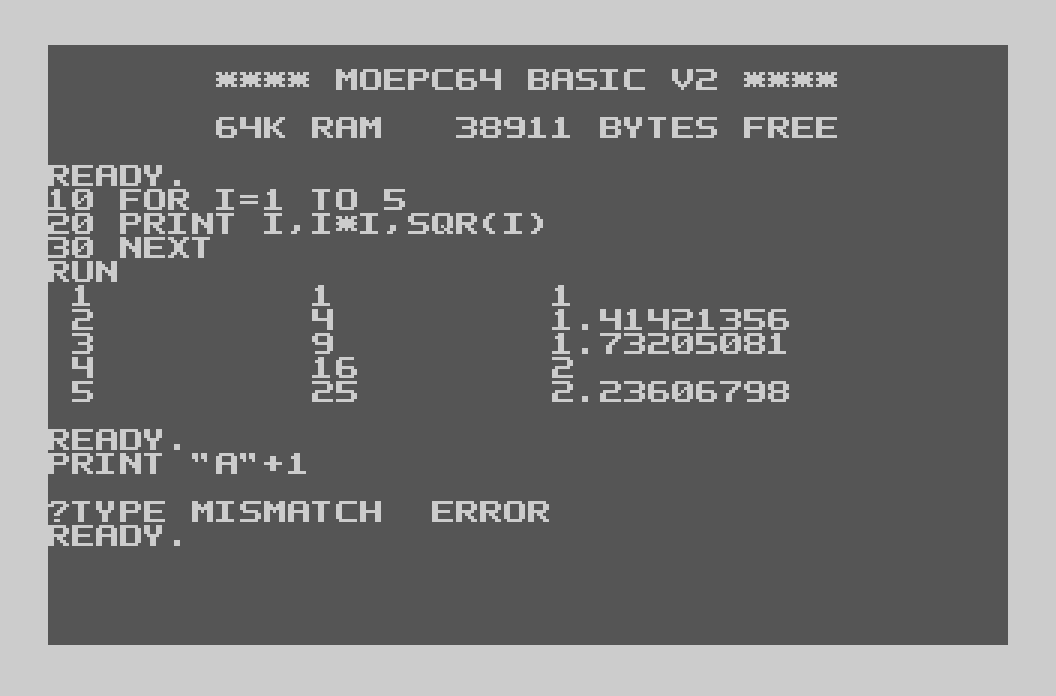}\shotgap
	\includegraphics[width=\shotwidth]{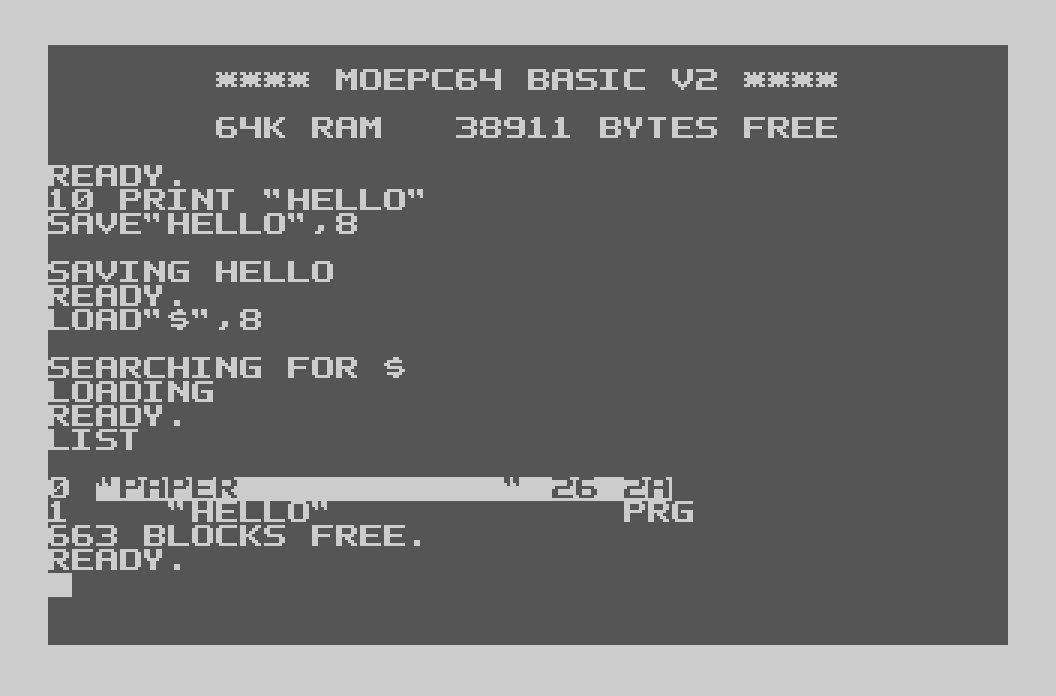}
	\caption{Screens of the emulator without any original ROM, in shades of gray. Left: a program is started and an error is reported. Right: a program is saved on the emulated drive, and the directory of the disk is listed.}
	\label{fig:screens}
\end{figure*}

Programs call routines of BASIC as well, for example those for calculation.
Every routine that is known by its address therefore has to start exactly there.
A new directive of our assembler, \code{AT}, sets this address and fills the gap before it.
It is used at 36 addresses. At 16 of them, it fills a gap, with \num{\basPad} bytes in total.
Apart from the start message, BASIC looks and behaves like the original.
The start message says V2, as on the C64, because the commands are those of BASIC~V2.
BASIC~V4 is a later version for other computers of Commodore, with additional commands for the floppy drive.
Fig.~\ref{fig:screens} shows two screens.

\subsection{DOS of the Floppy Drive}
\label{sec:dos}

Many programs need more than files from the floppy drive.
They send their own machine code to the drive and start it there.
Fast loaders do this in order to replace the slow protocol of the serial bus, and so does GEOS, a graphical operating system for the C64.
A replacement at the level of files is not enough for them.

The emulator therefore emulates the drive as a computer of its own, with its 6502, its two interface chips, its motor, and the magnetic signal on the disk.
Our DOS uses the same method as the KERNAL: C functions behind opcode \addr{02}, now in the processor of the drive.
It has two parts that run at the same time, as in the original.
The main part receives commands and handles files.
The second part is called by an interrupt every \SI{15}{\milli\second}.
It moves the head, reads and writes blocks, and executes jobs that the main part or a program has put into a queue in memory.

Programs in the drive call routines of the original DOS as well, for example to find a block on the disk.
We provide \num{\dosCalls} of these entry points.
A call to any other address just returns.
The whole ROM image uses \num{\dosBytes} of \num{16384} bytes.

For speed, the emulator also has a simple drive that serves files directly from the disk image.
It is the default.
With the first command that it cannot execute, the emulated drive takes over, and open files stay open.

\subsection{Character Set}

The character set consists of 512 patterns with $8 \times 8$ dots, of which one half is the inverse of the other.
We drew all letters, digits, and signs ourselves.
The graphics characters of the C64 are lines, blocks, and corners that have to fit together across characters, so most of them leave no choice.

\subsection{A Compiler for the 6502}
\label{sec:compiler}

The C functions run on the computer that hosts the emulator.
With a compiler for the 6502, they can also become a normal ROM, without the special opcode.
The 6502 is a difficult target for C.
It has only three registers with 8~bits each, a stack of 256~bytes, and no simple way to access variables on this stack.
In addition, our code has to fit into ROMs of a fixed size.

C compilers for the 6502 exist, for example cc65~\cite{cc65} and llvm-mos~\cite{llvmmos}.
Our functions, however, have to lie between the fixed entry points.
Many of these gaps have only a few bytes, so the functions have to be cut into pieces.
We did not try to adapt one of these compilers to this task and wrote our own, with \num{\mcCompiler} lines of Python.
It supports C except for floating-point numbers and a few other features that we do not need.
It always translates the whole program at once.
This allows four measures, and llvm-mos uses similar forms of the first two~\cite{llvmmos}:
\begin{itemize}
	\item Every variable has a fixed address instead of a place on the stack.
		Functions that are never active at the same time share their addresses.
	\item The variables that are used most often lie in the first 256~bytes of the memory, which the processor reads with shorter and faster instructions.
	\item Sequences of instructions that occur several times become subroutines.
	\item Functions that are called by an interrupt have memory of their own, because they can stop any other function at any time.
\end{itemize}
We tested the compiler with \num{\mcFuzz} random programs, similar to the method of Yang et~al.~\cite{yang2011}.
All of them give the same results as with an established compiler (Clang).
They do not exclude other errors, as Section~\ref{sec:behavior} shows.

The starting point is the C code that the emulator uses.
For the DOS, \num{\mcPortDos} lines of C replace the parts that differ on a real processor, for example the access to registers.
For the KERNAL, \num{\mcPortKernal} lines replace about three quarters of the code: the parts that differ, such as the pulses on the tape, and many functions that had to become shorter to fit into the ROM.
Functions that wait for an event become simpler, because they can wait in a loop.
The compiler knows the addresses of the entry points but nothing else about the original.
\section{Evaluation}
\label{sec:evaluation}

The evaluation answers six questions.
\textbf{Q1:} How similar is the replacement to the original as a sequence of bytes?
\textbf{Q2:} Does it behave in the same way?
\textbf{Q3:} Which differences remain?
\textbf{Q4:} Do existing programs run?
\textbf{Q5:} Is it as fast as the original?
\textbf{Q6:} Can the C functions become normal ROMs?
All measurements use the emulator itself, once with the original ROMs and once with ours.
The original ROMs are not part of the emulator.
Section~\ref{sec:seen} describes what else they were used for during the development.

\subsection{Q1: Similarity}
\label{sec:similarity}

We compared our ROM images with the original ones and looked for equal sequences at any address.
We count sequences of at least eight bytes, which are about three or four instructions.
Table~\ref{tab:runs} shows the results for the KERNAL.
Its first column belongs to a first version of the KERNAL in assembly language, which we discarded (Section~\ref{sec:ai}).
Its last two columns belong to Section~\ref{sec:machine}.
The KERNAL contains tables whose content is fixed by their function: the jump table, the vectors, and the assignment of characters to keys.
They are the same in every compatible KERNAL, so we count them separately.
In the final version, they take \num{\kerTables} of the \num{\kerBytes} bytes: \num{268} for the keyboard, \num{124} for the jump table and the vectors of the processor, and \num{32} for the initial values of the vectors in RAM.
All of them are equal to the original.
The remaining code of our KERNAL shares a single sequence of eight bytes with the original.
It is the end of the interrupt routine, which restores the registers in the order given by the start of the routine.
The ROM image of the DOS has no equal sequence of eight or more bytes.

\begin{table}
	\centering
	\caption{Share of code in byte sequences that also occur in the original, without the fixed tables}
	\label{tab:runs}
	\begin{tabular}{@{}lrrrr@{}}
		\toprule
		& \multicolumn{3}{c}{\textbf{KERNAL}} & \textbf{DOS} \\
		\cmidrule(lr){2-4}\cmidrule(l){5-5}
		& \textbf{First} & \textbf{Final} & \textbf{Transl.} & \textbf{Transl.} \\
		& \textbf{(assembly)} & \textbf{(C calls)} & \textbf{(from C)} & \textbf{(from C)} \\
		\midrule
		Bytes of code & \num{3622} & \num{\kerCode} & \num{\mcCode} & \num{\mcDosBytes} \\
		In sequences of $\geq 8$ & \SI{35}{\percent} & \SI{2}{\percent} & \SI{9}{\percent} & \SI{4}{\percent} \\
		In sequences of $\geq 12$ & \SI{24}{\percent} & \SI{0}{\percent} & \SI{5}{\percent} & \SI{1}{\percent} \\
		In sequences of $\geq 16$ & \SI{16}{\percent} & \SI{0}{\percent} & \SI{2}{\percent} & \SI{1}{\percent} \\
		In sequences of $\geq 24$ & \SI{7}{\percent} & \SI{0}{\percent} & \SI{0}{\percent} & \SI{0}{\percent} \\
		\bottomrule
	\end{tabular}
\end{table}

BASIC is a different case.
The BASIC of the C64 goes back to the same source code~\cite{hanselman2025}, and all known addresses are the same.
Equal bytes are therefore expected.
Table~\ref{tab:basic} gives the origin of every byte.
Of all \num{\basBytes} bytes, \SI{84}{\percent} come from lines of Microsoft's source that we did not change.
Another \num{\basOwnSame} bytes come from our own lines and are equal to the original at the same address.
About half of them, \num{\basTexts} bytes, are the error messages and the table of their addresses, and 18 of the 29 messages are the same in Microsoft's source.
Most of the others result from the fixed addresses and from the way in which the KERNAL has to be called.
For example, five short routines start at addresses that are only six bytes apart, and each of them has to call a KERNAL function and check for an error.
We consider about 150 to 250 of these bytes replaceable, but only by changes that serve no other purpose.
We did not make them.

\begin{table}
	\centering
	\caption{Origin of the bytes in our BASIC}
	\label{tab:basic}
	\begin{tabular}{@{}lrr@{}}
		\toprule
		\textbf{Source line} & \textbf{Equal to the} & \textbf{Different} \\
		            & \textbf{original} & \\
		\midrule
		Microsoft, unchanged & \num{\basMsSame} & \num{\basMsDiff} \\
		New or changed by us & \num{\basOwnSame} & \num{\basOwnDiff} \\
		Filled gaps & \num{0} & \num{\basPad} \\
		\bottomrule
	\end{tabular}
\end{table}

In the character set, 82 of the 256 patterns are equal to the original.
All of them are blank characters or graphics characters made of lines and blocks.
No letter, digit, or punctuation mark is equal.

These numbers describe facts about bytes.
They are not a legal assessment.

\subsection{Q2: Behavior}
\label{sec:behavior}

Five programs compare the replacement with the original.
Each of them runs two emulated computers next to each other, one with the original ROMs and one with ours, and gives both the same input.
Table~\ref{tab:behavior} summarizes the results.

\begin{table*}
	\centering
	\caption{Comparison with the original ROMs}
	\label{tab:behavior}
	\begin{tabular}{@{}lllrr@{}}
		\toprule
		\textbf{Part} & \textbf{Input} & \textbf{Compared} & \textbf{Tests} & \textbf{Different} \\
		\midrule
		BASIC & fixed lines and programs, with files & screen, variables, memory, disk & \num{\cmpBasFixed} & 0 \\
		BASIC & random lines, 60 runs with 100 lines each & screen, variables, memory & \num{\cmpBasRandom} & 0 \\
		KERNAL & 65 keys with 16 combinations of both SHIFT keys, C=, and CTRL & keyboard buffer and variables after every scan & \num{1040} & 0 \\
		KERNAL & typed lines with cursor movement & characters read, screen, variables & 400 & 0 \\
		KERNAL & printed characters, two positions of the screen memory & screen, colors, variables after every character & \num{48000} & 0 \\
		KERNAL & fixed operations of the tape recorder & screen, variables, memory, bytes on the tape & \num{\cmpTape} & 0 \\
		KERNAL & random bytes over RS-232, 400 runs & bits on the line, bytes read, status & \num{400} & 3 \\
		DOS & fixed operations over the serial bus & answers, disk & \num{\cmpDosFixed} & 0 \\
		DOS & random operations over the serial bus, 100 runs & answers, disk & \num{\cmpDosRandom} & 0 \\
		\bottomrule
	\end{tabular}
\end{table*}

For BASIC, the input is a line of text.
After its execution, the screen, the variables, and the memory up to address \addr{CFFF} must be equal.
Memory that has no meaning after a command, such as intermediate results, is ignored.
The random lines contain expressions, commands in random order, and programs that are listed and started.
Most of them cause an error in BASIC, and then the error message has to be the same.

Two results are left out: the value of the clock, and the counter of a loop that is stopped from the keyboard.
They depend on the exact time, and our functions do not take exactly as long as the original (Section~\ref{sec:speed}).

For the KERNAL, the program calls functions directly and compares registers, variables, and the screen.
Files are tested with the simple drive and with the emulated drive, in four runs with different delays.
These runs include reading, writing, comparing, missing files, and the commands of the drive, and they show no difference.

For the tape, both computers have a recorder of their own.
The test presses their keys, saves and loads programs and data files, presses STOP in the middle, and exchanges the two tapes.
Some operations also damage single pulses, so that the second copy of a block is needed.

For RS-232, a simulated device is connected to each of the two emulated computers, the one with the original ROMs and the one with ours.
It measures every bit that the computer sends, and it sends bytes to the computer, some of them with errors.
The runs differ in the speed, from 50 to 2400 bits per second, and in the format of a byte.
Three of the 400~runs differ, all of them at 2400 bits per second.
In these cases, the original misread a bit or missed an error, and ours was right.

For the DOS, the test program takes the place of the C64 and controls the bus itself.
An operation is, for example, to open a file, to read some bytes, or to delete a file.
After certain operations, the two disks are compared block by block.
The unused remainder of a block does not count.
The random operations avoid some errors of the original (Section~\ref{sec:differences}), after which the two disks can no longer be compared.
For the same reason, 14 of the 100 runs end early, when the original looks for a second drive.

A test only finds errors in the situations that it creates.
We therefore had the code reviewed by a second language model of the same provider.
It found several errors in the DOS and in the compiler that no test had shown.
For example, the DOS has relative files, in which a program can read and write single records.
As the ninth file of a disk, such a file destroyed the directory entries of the first eight.
We corrected the errors, added their situations to the tests, and repeated all tests.
Table~\ref{tab:behavior} shows the results of the corrected version.

\subsection{Q3: Known Differences}
\label{sec:differences}

The tests do not cover everything, and some differences are intended.
The documentation of our ROMs lists all differences that we know of, and these are the most important ones.
\begin{itemize}
	\item The original KERNAL shifts the first byte that it receives over RS-232 by one bit, ours does not.
		If the line is interrupted during a byte with fewer than 8~bits, the original mostly reports a wrong stop bit, while ours reports the interrupted line.
	\item Our KERNAL accepts tapes with a larger deviation from the right speed.
		Ours loaded a recording at all tested speeds from \SI{75}{\percent} to \SI{140}{\percent}.
		The original loaded it from \SI{90}{\percent} to \SI{110}{\percent}, but not at \SI{80}{\percent} and \SI{120}{\percent}.
	\item Our DOS can have more files open at the same time.
	\item We did not imitate errors of the original DOS.
		After some failed commands, for example the copy of a missing file, it does not release a part of its memory until the drive is switched off.
		Later, it can mix up open files: in one of our runs, the data of one file ended up in another one.
		It can also lose records of a relative file.
	\item If a file is missing, the original sometimes looks for it on a second drive, which the 1541 does not have, and reports that this drive is not ready.
		Ours reports the missing file.
	\item The original sometimes writes a wrong number of free blocks for one track to the disk, for example when the directory needs another block for a new relative file.
		Ours writes the right number.
	\item After a change of the disk, \code{LOAD"*"} loads the first program of the new disk with our DOS, while the original looks for the last program of the old one.
	\item In rare cases, the original KERNAL waits forever for a signal that the drive has already ended.
		Ours stops after \SI{0.1}{\second}.
	\item With our ROMs, the clock of BASIC loses fewer ticks while a file is loaded.
		This clock is the variable TI, which counts 60 ticks per second.
		After loading a file of 81~blocks, it was 2220 with the original ROMs and 2504 with ours.
\end{itemize}

\subsection{Q4: Programs}
\label{sec:programs}

Tests with synthetic input do not show whether real programs run.
We therefore used 16 files with six commercial games of the 1980s, some of them in several versions, and compared the start with the original ROMs and with ours.
All of them start and show the same pictures.
With the emulated drive and our DOS, 18 disks with these games run.
The author also played one of these games, which asks for a change of the disk between its levels, without any problem.

These games are old, so we added eight free games that were written after the commercial time of the C64: Balls like a Frog, C64anabalt, LuftrauserZ, Metal Warrior~4, Rescuing Orc, Super Bread Box, Tiger Claw, and Wolfling.
Two of them are cartridges, which the emulator does not support, so we added simple support for cartridges to a copy of the emulator for this test.
Four of the eight games ran immediately.
The other four relied on properties that our tests had not covered.
Three of these properties belong to the KERNAL, and Section~\ref{sec:lessons} describes them.

The fourth one belongs to the emulator, because Metal Warrior~4 stopped with the original ROMs as well.
Its loader sends two bits every eight clock cycles, and the time to spare is a single cycle.
The emulated drive saw each signal of the C64 one cycle too early.
Our comparisons could not find this error, because it was the same on both sides.
After these corrections, we repeated the tests of Section~\ref{sec:behavior}.
All eight games now start with the original ROMs and with ours.
We compared three screens of each game, from its title to its menu or its first level, with the C functions and with the translated ROMs of Section~\ref{sec:machine}.
They are the same as with the original ROMs, except for moving parts in 8 of these 48 pictures: a scrolling or changing text, an animated title, or figures at another position.

C64anabalt is also available as a recording of a cassette, and at first it did not load with our KERNAL.
The original reads the tape in the routine of the interrupt.
The program on this cassette overwrites the vector of the interrupt while it is being loaded.
From this moment, nothing reads the tape anymore, so LOAD ends early, and the program loads the rest with a faster format of its own.
Our KERNAL does not need the interrupt for the tape, so it now looks for this case and ends LOAD as well.

After the review of the code, we added 14 more games of the 1980s on disks: Arkanoid, Barbarian, Boulder Dash, Boulder Dash~II, Commando, Gauntlet, Ghostbusters, H.E.R.O., Nibbly, Pac-Man, Pitstop, Pitstop~II, Super Cycle, and Wonder Boy.
Wonder Boy did not start at first.
It switches off the STOP key with an address in the middle of a routine of the KERNAL, where our ROM had no entry.
After this correction, all 14 games look the same with the original ROMs, with the C functions, and with the translated ROMs, except for moving parts.
We compared eleven of them up to the running game, and the other three up to the title or a menu.

The hardest test was GEOS~1.2 with its windows and its mouse pointer.
It has its own functions for the serial bus and its own code in the drive.
It starts, copies files, and opens its word processor geoWrite.

\subsection{Q5: Speed}
\label{sec:speed}

The speed matters because some programs depend on it.
We measured single functions of the KERNAL, programs in BASIC, and the floppy drive.
Table~\ref{tab:speed} shows a selection.
Its last column belongs to Section~\ref{sec:machine}.

\begin{table}
	\centering
	\caption{Time of the original, and of our versions relative to it}
	\label{tab:speed}
	\begin{tabular}{@{}lrrr@{}}
		\toprule
		& \multicolumn{1}{c}{\textbf{Original}} & \multicolumn{1}{c}{\textbf{Final}} & \multicolumn{1}{c@{}}{\textbf{Transl.}} \\
		& & \multicolumn{1}{c}{\textbf{(C calls)}} & \multicolumn{1}{c@{}}{\textbf{(from C)}} \\
		\midrule
		\emph{KERNAL functions} & \multicolumn{1}{c}{\emph{cycles}} & \multicolumn{1}{c}{\emph{factor}} & \multicolumn{1}{c@{}}{\emph{factor}} \\
		\midrule
		Read a key, none pressed & \num{\spGetinO} & \num{\spGetinC} & \num{\spGetinT} \\
		Scan the keyboard, one key held & \num{\spScanO} & \num{\spScanC} & \num{\spScanT} \\
		Interrupt without a key & \num{\spIrqO} & \num{\spIrqC} & \num{\spIrqT} \\
		Print a letter & \num{\spLetterO} & \num{\spLetterC} & \num{\spLetterT} \\
		Print DEL in a line & \num{\spDelO} & \num{\spDelC} & \num{\spDelT} \\
		Print RETURN, screen scrolls & \num{\spScrollO} & \num{\spScrollC} & \num{\spScrollT} \\
		Clear the screen & \num{\spClearO} & \num{\spClearC} & \num{\spClearT} \\
		\midrule
		\emph{Programs in BASIC} & \multicolumn{1}{c}{\emph{seconds}} & \multicolumn{1}{c}{\emph{factor}} & \multicolumn{1}{c@{}}{\emph{factor}} \\
		\midrule
		Eight benchmarks of 1977/78 & \num{\spBmO} & \num{\spBmC} & \num{\spBmT} \\
		Print 300 numbers & \num{\spNumO} & \num{\spNumC} & \num{\spNumT} \\
		\midrule
		\emph{Floppy drive, \num{12800} bytes} & \multicolumn{1}{c}{\emph{seconds}} & \multicolumn{1}{c}{\emph{factor}} & \multicolumn{1}{c@{}}{\emph{factor}} \\
		\midrule
		LOAD & \num{\spLoadO} & \num{\spLoadC} & \num{\spLoadT} \\
		SAVE & \num{\spSaveO} & \num{\spSaveC} & \num{\spSaveT} \\
		\bottomrule
	\end{tabular}
\end{table}

During the measurement of single functions, the screen was off and no other interrupt occurred, so every run gives the same number.
The benchmarks in BASIC are those of Rugg and Feldman~\cite{rugg1977} with a later addition.
They consist of loops, calculations, and subroutines, and we left out their messages.
The time of the floppy drive depends on the position of the disk at the start.
We therefore started each transfer at eight positions of the disk, spread over one turn, and give the median.
The eight results differ by less than \SI{1}{\percent}.
In these rows, our KERNAL works together with our DOS, in the column ``Final'' as C functions and in ``Transl.'' as translated ROMs.

The factors differ widely, and there are three reasons.
First, a C function takes no time unless we state one (Section~\ref{sec:waiting}).
We did this only where a user could notice the difference, and with one value for almost all printed characters.
The original needs between \num{\spCharMin} and \num{\spCharMax}~cycles for them, depending on the character.
Second, a translated function has fixed costs, for example to save the registers.
They hardly matter for a long function, but they dominate a short one, such as reading a key.
Third, most programs spend little time in the KERNAL.
A calculation runs only the code of BASIC, which is nearly the same in all versions, so the factor is almost~1.
Our C functions are \SI{1}{\percent} faster because of their short interrupt, which occurs 60~times per second.
Printed numbers scroll the screen, and the factor of the translated version is close to that of scrolling.

The cycles per instruction explain only a small part of the differences.
For \num{\spFunctions} functions, their median is \num{\spCpiO} for the original and \num{\spCpiT} for the translated KERNAL.
Above all, the compiler needs more instructions, \num{\spOps}~times as many in the geometric mean.

Loading is \SI{\spLoadGain}{\percent} faster with our C functions.
The original has to store each byte, test the STOP key, and prepare the next transfer.
Our functions do the same in zero time and keep only the pauses of the bus.
The difference does not matter in practice, and all programs of Section~\ref{sec:programs} load.
Fast loaders depend on the exact time, but they bring their own functions for the bus, which take the same time as before.

\subsection{Q6: Translation Into Machine Code}
\label{sec:machine}

In a last experiment, we translated the C functions of the KERNAL and the DOS with the compiler of Section~\ref{sec:compiler}.
Both are then normal ROMs again.
The experiment also shows how similar two programs become only because they serve the same interface.

Both fit into their ROMs.
The KERNAL takes \num{\mcBytes} bytes including the tables, and \num{\mcFree} bytes remain free.
It may also use the last 50~bytes of BASIC, which only fill a gap there.
The first complete translation with RS-232 was \num{\mcTooLong}~bytes too long.
Shorter C functions and a better compiler made it fit, and they also made most functions faster.
The DOS takes \num{\mcDosBytes} bytes, and \num{\mcDosFree} bytes remain free.
The translated KERNAL needs \num{\mcMemory} bytes of memory for its variables that the original uses for other purposes, mainly for the tape recorder.

We repeated the tests of Section~\ref{sec:behavior} and ignored these \num{\mcMemory} bytes.
There is no difference for keys, typed lines, printed characters, and the tape.
Over RS-232, the same three runs differ as with the C functions.
Interrupts reach a program in the same clock cycle.
Files on the emulated drive were tested in eight runs with different delays, without a difference.
The \num{\cmpBasRandom} random lines of BASIC and \num{\mcBasFixed} of the fixed ones show no difference either.
The other fixed lines use the simple drive, which only works with our C functions and with the original KERNAL.
For the DOS, all \num{\cmpDosFixed} fixed and \num{\mcDosRandom} random operations give the same result as the original.

Each of these tests uses only one translated ROM together with an original one.
When we first combined both, loading stopped at the first byte.
After \SI{0.25}{\milli\second} without a signal, the KERNAL has to assume that the last byte of the file follows.
Its waiting loop had become faster with an improvement of the compiler and took only about half of this time.
The original DOS answers earlier, so no test had failed, but the translated DOS needs \SI{0.18}{\milli\second}.
We corrected the loop and added the combination to the tests.

GEOS showed another error of this kind.
After its last command, it waits for about 330 clock cycles, and by then the drive has to have released the data line.
The translated DOS needed up to 440~cycles if an interrupt came in between, and GEOS then received wrong data.
Both versions of our DOS now release the line before anything else.

Two games depend on details of LOAD that we only noticed when the translated KERNAL had become shorter (Table~\ref{tab:lessons}).
Super Cycle jumps to the second instruction of LOAD, where our ROMs had no entry.
With the C functions, the game ran, but one of its files was never loaded, and we had not noticed it.
Gauntlet is loaded over the stack, so that the return at the end of LOAD starts it, but an address of our KERNAL was still on the stack.
Both cases are now part of the tests.

The first six games, the 22 later ones, and GEOS start with both translated ROMs.

The translated ROMs are slower than the original, as the last column of Table~\ref{tab:speed} shows.
This includes loading, which was faster than with the original in Section~\ref{sec:speed}.
There, the functions were C code of the emulator, which takes no time.
Here, they consist of 6502 instructions, and each of them takes its cycles.
Saving suffers most.
The side that sends sets the pace of the bus, and this is the KERNAL when a file is saved.
The original KERNAL has to handle every single bit as well, but its code was written by hand.
Ours was translated for a small size: the functions that change a line of the bus are subroutines, and every bit needs several calls of them.
With the translated KERNAL and the original DOS, each saved byte takes about \num{\spSaveByte}~cycles longer than with both original ROMs.

GEOS shows the effect best.
From switching on to its desktop, it takes \SI{\geosO}{\second} with the original ROMs, \SI{\geosC}{\second} with the C functions, and \SI{\geosT}{\second} with the translated ROMs.
The translated DOS needs more time for each block, so the next one has already passed the head, and the drive waits for another turn of the disk.

The last two columns of Table~\ref{tab:runs} show the similarity.
In the KERNAL, \SI{9}{\percent} of the code lies in sequences of at least eight bytes that also occur in the original.
These are \num{\mcEqual} bytes in \num{\mcRuns} sequences.
The value of \SI{2}{\percent} in the column before it does not contradict this: it only covers the \num{\kerCode} bytes of code that call the C functions, not the functions themselves.
Of the \num{\mcEqual} bytes, \num{\mcData} are texts and tables, for example the word LOADING and the codes of the 16~colors.
Most of the others copy registers to given variables or write given values to the hardware.
A few follow from the C code: it compares four keys in the same order as the original, although any order would do.
The longest sequence of instructions has 19~bytes and takes a key out of the keyboard buffer.

In the DOS, the share is \SI{4}{\percent}, \num{\mcDosEqual} bytes in \num{\mcDosRuns} sequences, and \num{\mcDosData} of them are texts and tables.
The longest sequence has 39~bytes.
It consists of four short functions and the start of a fifth, each of which changes one line of the bus.
Their addresses are part of the interface, so their order is given.

The first version of the KERNAL in assembly language had \num{\firstEqual} equal bytes for the same interface, although it supported neither the tape recorder nor RS-232.
The interface alone thus explains at most about half of them.
This is a rough estimate, because a compiler arranges instructions differently.
\section{What Programs Rely On}
\label{sec:lessons}

The documented interface was the easy part.
Most of the work went into properties that no book lists as an interface.
Table~\ref{tab:lessons} shows examples that we found because a comparison failed or a program stopped.

\begin{table*}
	\centering
	\caption{Undocumented properties of the firmware that turned out to be necessary}
	\label{tab:lessons}
	\begin{tabular}{@{}l@{\hspace{8pt}}p{95mm}@{\hspace{8pt}}p{68mm}@{}}
		\toprule
		\textbf{Part} & \textbf{Property of the original} & \textbf{Effect without it} \\
		\midrule
		KERNAL & The bus routines read a timer's interrupt register, which clears waiting interrupts. & GEOS stays in an endless interrupt. \\
		KERNAL & After ``ready to send'', the line stays in this state for some time. & The floppy drive misses the signal, and loading stops. \\
		KERNAL & The path from an interrupt to the program's handler takes a fixed number of cycles. & Color changes on the screen move. \\
		KERNAL & LOAD calls the vector for the STOP key before every byte. & A game that controls its own loading there does not start. \\
		KERNAL & The second instruction of LOAD also serves as an entry. & A game does not load one of its files. \\
		KERNAL & While LOAD stores a byte, nothing of its own is on the stack. & A game that is loaded over the stack does not start. \\
		KERNAL & The end of the memory test, which sets the limits of the memory, has its own entry. & Two cartridges do not start. \\
		KERNAL & The counter for the bits of a byte is zero after a transfer. & A loader assumes a simulated drive and loads slowly. \\
		KERNAL & Some addresses in the middle of the routine for the STOP key report that it is not pressed. Programs put them into its vector to switch the key off. & A game does not start. \\
		KERNAL & LOAD from tape ends when a program changes the interrupt vector. & A cassette with a fast loader does not load. \\
		DOS & A pulse of a certain length confirms the last byte of a file. & A game hangs while loading with the original KERNAL. \\
		DOS & The file name \code{"*"} skips directory entries that are not programs. & Three disks do not start. \\
		DOS & Some routines leave an undocumented result in a register. & GEOS does not start. \\
		DOS & The data line is free soon after the end of a command. & GEOS receives wrong data. \\
		DOS & The next block is read before it is requested. & The block has passed the head. Loading takes \SI{8}{\percent} longer. \\
		\bottomrule
	\end{tabular}
\end{table*}

We draw three conclusions from these cases.

First, side effects are part of the interface.
The routines for the serial bus, for example, also clear a waiting interrupt.
This is an accident of their implementation, but GEOS does not work without it.
Such cases are known as Hyrum's law: with enough users, somebody depends on every observable behavior of an interface~\cite{winters2020}.

Second, time is part of the interface.
On the serial bus, both sides are programs that watch the lines in a loop.
A signal that is too short for this loop is lost.
We found such cases only with the emulated drive, because the simple drive does not depend on time.
It was important to test all four combinations of KERNAL and DOS, since an error can be hidden if both sides are ours.
The translated ROMs showed the opposite case: each of them worked with an original partner, but they did not work together (Section~\ref{sec:machine}).

Third, random tests and real programs find different errors.
The random operations found errors in the bookkeeping of the DOS, for example a wrong number of blocks after appending to a file whose last block was full.
No game does this.
One error appeared only twice in about \num{68000} operations of an earlier series.
The C64 asked for the directory so early that the drive had not yet executed the command to open it, and the answer was empty.
Such an error of timing is only found by long runs.
Conversely, GEOS and the games found the errors with side effects, which no random test would have found, because we did not think of this kind of use.
Metal Warrior~4 is an example.
It writes a value into the counter for the bits, sends a command to the drive, and checks whether the value has changed.
If it has not, the game concludes that no real drive is connected.
The review by a second model found a third kind: errors in situations that neither the tests nor the programs had created.

A comparison also needs care on the side of the tests.
Several supposed errors were errors of the test programs.
A blinking cursor, for instance, changes the screen at a time that depends on the speed of the previous command.
We also had to decide which variables matter after a call.
\section{A Language Model as the Programmer}
\label{sec:ai}

The author did not write the code himself.
He set the goals, made the decisions, and tested the result, while an AI assistant wrote the code and the tests (see the declaration at the end of this paper).
The whole replacement was made within three days in December 2026.
The tape functions, RS-232, the compiler, and the translated ROMs were added on the second and third of these days.
This section reports on the origin of the code.

\subsection{The First Version}

The first KERNAL was written in 6502 assembly language.
The goal was a new program for the documented interface, not a copy.
The result worked with all games that we tried.
It was nevertheless discarded.
A comparison showed that \SI{35}{\percent} of its code lay in sequences of at least eight bytes that also occur in the original (Table~\ref{tab:runs}).

There are three possible explanations.
The interface leaves little choice in some places: a routine that stores three registers in three given variables looks the same for every author.
The assistant may also have read the original during the project, which we examine in Section~\ref{sec:seen}.
The third explanation is memory.
Commented listings of the C64 ROMs have been printed in books~\cite{angerhausen1984} and published on the web many times.
Research on language models shows that text which occurs often in the training data is reproduced more often~\cite{carlini2022}.
The assistant itself stated that it knew these listings, although such a statement is no proof.

The intention not to copy is therefore not sufficient.
It cannot remove knowledge from a model.
For the same reason, the usual separation into two teams, one that reads the original and one that only sees a description~\cite{samuelson2002}, does not work with a single model.
Our replacement was therefore not created without knowledge of the original, and we do not claim that it was.

Methods that make a model forget something are a topic of research.
Zhai et~al., for example, change the inner state of a model while it runs, so that it does not repeat what it has memorized~\cite{zhai2026}.
This requires access to the inside of the model, which the users of a commercial assistant do not have.

\subsection{What the Assistant Had Read}
\label{sec:seen}

The assistant works with commands, and all of them are kept in a log.
We searched this log for commands that show bytes or code of the original ROMs.
The search uses patterns and may have missed something.
It found three kinds of use.
\begin{itemize}
	\item Before the replacement was planned, the emulator still needed the original ROMs.
		At that time, the assistant disassembled the routines of the KERNAL for LOAD, SAVE, and the serial bus, \num{\seenKernal} bytes in total, and seven bytes of the jump table.
		It needed them in order to serve files directly from a disk image.
		The first KERNAL was written one day after the last of these commands.
	\item While Microsoft's BASIC was fitted to the known addresses, the assistant looked at \num{\seenBasic} bytes of the original at nine places.
		Three of our changes follow from this: LIST and END return through a vector, RUN closes all files, and line numbers are printed without a space in front.
	\item During the search for errors, it recorded the behavior of the original: the addresses that the processors pass through, the signals on the bus and on the tape, and the texts of the error messages.
		It did not look at the routines for the tape and RS-232 themselves.
\end{itemize}

The first point allows a test.
If reading had caused the similarity of the first KERNAL, the equal sequences would be concentrated in the routines that had been read.
They are not.
At the addresses of these routines, \SI{\seenShare}{\percent} of our code lay in equal sequences of at least eight bytes.
In the rest of the KERNAL, it was \SI{\unseenShare}{\percent}.
Of all equal bytes, \SI{\unseenEqual}{\percent} occur only in routines that had not been read.
Most of the similarity therefore comes from the interface or from the training data.
According to Section~\ref{sec:machine}, the interface explains at most about half of it.
The training data is thus the most likely source of the rest.

\subsection{The Final Version}

We did not change single instructions until the similarity disappeared, because this would only have hidden the problem.
We changed the design instead.
In C, and with the freedom to use the memory and the time of the emulator, the functions have a different structure for technical reasons.
There are no registers to save, no lack of space, and no jumps into the middle of other routines.
The comparison of bytes confirms the result, but only for the part that is still in ROM.

It does not say anything about the C code itself.
A program can follow the logic of another one without sharing its text, and methods to detect this are a topic of current research~\cite{meeus2026}.
We expect similar logic wherever the behavior dictates it, such as in the order of steps on the serial bus.

\subsection{Consequences for Similar Projects}

Four measures turned out to be useful, and they do not depend on the C64.
\begin{itemize}
	\item Measure the similarity early and automatically.
		Our tool needs a few seconds.
		Used earlier, it would have saved us the work on the first version.
	\item Prefer a source with a clear license over a new version from memory.
		With Microsoft's source, the origin of \SI{84}{\percent} of BASIC is documented line by line.
	\item Let the original judge the behavior.
		Several parts seemed to be finished until the next comparison failed.
	\item Let a second model review the code.
		In our case, it found situations that the tests of the first one had left out (Section~\ref{sec:behavior}).
\end{itemize}
\section{Limitations}
\label{sec:limitations}

Our KERNAL and DOS in C run only inside the emulator.
A real C64 stops at the first of our opcodes.
The translated ROMs of Section~\ref{sec:machine} do not have this limitation, but we have not tested them on a real C64 or in a real floppy drive.
The same holds for the tape and RS-232: the recordings of our tests were made inside the emulator, the serial device was simulated, and we have not read a real cassette.
We tried only one recording of another origin, the cassette of C64anabalt in Section~\ref{sec:programs}.
Those who need free ROMs for real hardware can use Open ROMs~\cite{openroms}, which are made for this purpose.
Our BASIC is normal 6502 code, but it needs our KERNAL: a combination with the original one did not start.

The comparison covers what we thought of.
The number of programs is small compared with the thousands that exist for the C64, and five of the 22 games that we added later did not run at first, so more programs will probably show more such cases.
Programs that jump to an address without an entry point of ours will fail, and we cannot list these programs in advance.
The same holds for programs that read the ROM as data, for example as a source of random numbers.

All measurements were made with one emulator.
An error of the emulated hardware affects both sides of a comparison and remains invisible, as the early signal in Section~\ref{sec:programs} shows.
Finally, the study describes a single project with a single assistant.
The share of \SI{35}{\percent} is one observation and not a general value for language models.
\section{Future Work}
\label{sec:future}

Our goal is full binary compatibility: every program that runs with the original ROMs should run with ours, without any change.
Only programs that use the bytes of the ROM as data, for example as random numbers, remain an exception.
We have not reached this goal yet, and a list of games that work cannot prove it.

The next step is therefore a measurement with several hundred programs.
For each program, we want to record which addresses of the ROMs it calls or reads, which vectors it changes, and which code it sends to the floppy drive.
This will show which parts of the firmware programs really use, and which of them our replacement lacks.
The same programs will also allow a comparison with Open ROMs as the existing free replacement.

For our compiler, a comparison with cc65 and llvm-mos is missing.
The same C functions should serve as input for all three, so that we can compare size and speed.

The similarity of the first KERNAL was measured only once.
We want to repeat this experiment, so that one value becomes a range.
Finally, the translated ROMs have to run in a real C64 and in a real floppy drive.
\balance %
\section{Conclusion}
\label{sec:conclusion}

An emulator of the C64 does not need the original firmware.
Known addresses in ROM, with functions of the emulator behind them, were enough for the BASIC programs and games that we tested, and even for an operating system with its own code in the floppy drive.
The free source code of Microsoft made the BASIC possible, and the comparison with the original made the result reliable.
With a compiler for the 6502, such functions even become normal ROMs again.
The remaining risk lies in properties that nobody has written down.
Each program that relies on such a property adds one more line to Table~\ref{tab:lessons}.

The project also shows a new side of an old problem.
A language model can write compatible firmware in days, but it brings along what it has read.
Those who care about the origin of their code have to measure it.
\section*{Availability}

The emulator, the ROMs, the compiler, and the test programs are available as source code under the MIT license~\cite{moepc64}.
The original ROMs are not included.

\section*{Use of Generative AI}

The emulator, the replacement ROMs, the compiler, the test programs, and the drafts of this text were written by an AI assistant (Claude by Anthropic, used through Claude Code).
A second model of the same provider reviewed the code.
The author defined the goals, made the design decisions, and tested the program.
He reviewed the text.
He takes full responsibility for the content of this paper.

\bibliographystyle{IEEEtran}
\bibliography{references}

\begin{thebibliography}{10}
\providecommand{\url}[1]{#1}
\csname url@samestyle\endcsname
\providecommand{\newblock}{\relax}
\providecommand{\bibinfo}[2]{#2}
\providecommand{\BIBentrySTDinterwordspacing}{\spaceskip=0pt\relax}
\providecommand{\BIBentryALTinterwordstretchfactor}{4}
\providecommand{\BIBentryALTinterwordspacing}{\spaceskip=\fontdimen2\font plus
\BIBentryALTinterwordstretchfactor\fontdimen3\font minus
  \fontdimen4\font\relax}
\providecommand{\BIBforeignlanguage}[2]{{%
\expandafter\ifx\csname l@#1\endcsname\relax
\typeout{** WARNING: IEEEtran.bst: No hyphenation pattern has been}%
\typeout{** loaded for the language `#1'. Using the pattern for}%
\typeout{** the default language instead.}%
\else
\language=\csname l@#1\endcsname
\fi
#2}}
\providecommand{\BIBdecl}{\relax}
\BIBdecl

\bibitem{rosenthal2015}
D.~S.~H. Rosenthal, ``Emulation \& virtualization as preservation strategies,''
  report, Andrew W. Mellon Foundation,
  \url{https://digital.library.unt.edu/ark:/67531/metadc799755/}, 2015.

\bibitem{farrand2012}
B.~Farrand, ``Emulation is the most sincere form of flattery: Retro videogames,
  {ROM} distribution and copyright,'' \emph{IDP. Revista de Internet, Derecho y
  Pol{\'i}tica}, no.~14, pp. 5--18, 2012.

\bibitem{leemon1984}
S.~Leemon, \emph{Mapping the {Commodore} 64}.\hskip 1em plus 0.5em minus
  0.4em\relax COMPUTE! Publications, 1984.

\bibitem{angerhausen1984}
M.~Angerhausen, A.~Becker, L.~Englisch, and K.~Gerits, \emph{The Anatomy of the
  {Commodore} 64}.\hskip 1em plus 0.5em minus 0.4em\relax Abacus Software,
  1984.

\bibitem{agnew2003}
A.~Agnew, A.~Sulmicki, R.~Minnich, and W.~Arbaugh, ``Flexibility in {ROM}: A
  stackable open source {BIOS},'' in \emph{Proc. USENIX Annual Technical Conf.
  (USENIX ATC), FREENIX Track}, 2003, pp. 115--124.

\bibitem{cbios}
{C-BIOS Association}, ``{C-BIOS},'' \url{https://cbios.sourceforge.net},
  accessed: Dec. 23, 2026.

\bibitem{aros}
{AROS Development Team}, ``{AROS Research Operating System},''
  \url{https://aros.sourceforge.io}, accessed: Dec. 23, 2026.

\bibitem{emutos}
{EmuTOS Development Team}, ``{EmuTOS},'' \url{https://emutos.sourceforge.io},
  accessed: Dec. 23, 2026.

\bibitem{openroms}
{MEGA65 Project}, ``Open {ROMs},'' \url{https://github.com/MEGA65/open-roms},
  accessed: Dec. 23, 2026.

\bibitem{gardnerstephen2019}
P.~Gardner-Stephen, ``Free and open-source replacement {ROMs} for the {C64},''
  \emph{Making a C64/C65 Compatible Computer},
  \url{https://c65gs.blogspot.com/2019/05/free-and-open-source-replacement-roms.html},
  May 2019.

\bibitem{vicemanual}
{VICE Team}, ``{VICE} manual, section 6.12,''
  \url{https://vice-emu.sourceforge.io/vice_6.html}, accessed: Dec. 23, 2026.

\bibitem{mckeeman1998}
W.~M. McKeeman, ``Differential testing for software,'' \emph{Digital Technical
  Journal}, vol.~10, no.~1, pp. 100--107, 1998.

\bibitem{yang2011}
X.~Yang, Y.~Chen, E.~Eide, and J.~Regehr, ``Finding and understanding bugs in
  {C} compilers,'' in \emph{Proc. 32nd ACM SIGPLAN Conf. Programming Language
  Design and Implementation (PLDI)}, 2011, pp. 283--294.

\bibitem{martignoni2009}
L.~Martignoni, R.~Paleari, G.~{Fresi Roglia}, and D.~Bruschi, ``Testing {CPU}
  emulators,'' in \emph{Proc. 18th Int. Symp. Software Testing and Analysis
  (ISSTA)}, 2009, pp. 261--272.

\bibitem{carlini2022}
N.~Carlini, D.~Ippolito, M.~Jagielski, K.~Lee, F.~Tram{\`e}r, and C.~Zhang,
  ``Quantifying memorization across neural language models,'' in \emph{Proc.
  11th Int. Conf. Learning Representations (ICLR)}, 2023.

\bibitem{meeus2026}
M.~Meeus, A.~Ramakrishna, S.~Hu, M.~Grange, Z.~Xu, and L.~Melis, ``Detecting
  functional memorization in code language models,'' arXiv:2606.12764, 2026.

\bibitem{dunkels2006}
A.~Dunkels, O.~Schmidt, T.~Voigt, and M.~Ali, ``Protothreads: Simplifying
  event-driven programming of memory-constrained embedded systems,'' in
  \emph{Proc. 4th Int. Conf. Embedded Networked Sensor Systems (SenSys)}, 2006,
  pp. 29--42.

\bibitem{hanselman2025}
S.~Hanselman and S.~Haffner, ``Bringing {BASIC} back: {Microsoft}'s 6502
  {BASIC} is now open source,'' \emph{Microsoft Open Source Blog},
  \url{https://opensource.microsoft.com/blog/2025/09/03/microsoft-open-source-historic-6502-basic/},
  Sep. 2025.

\bibitem{msbasic}
{Microsoft}, ``Microsoft {BASIC} for 6502 microprocessor, version 1.1,''
  \url{https://github.com/microsoft/BASIC-M6502}, 2025.

\bibitem{cc65}
{cc65 Contributors}, ``cc65: A freeware {C} compiler for 6502 based systems,''
  \url{https://cc65.github.io}, accessed: Dec. 23, 2026.

\bibitem{llvmmos}
{llvm-mos Contributors}, ``llvm-mos: Port of {LLVM} to the {MOS} 6502 and
  related processors,'' \url{https://github.com/llvm-mos/llvm-mos}, accessed:
  Dec. 23, 2026.

\bibitem{rugg1977}
T.~Rugg and P.~Feldman, ``{BASIC} timing comparisons,'' \emph{Kilobaud}, no.~6,
  pp. 66--70, 1977.

\bibitem{winters2020}
T.~Winters, T.~Manshreck, and H.~Wright, \emph{Software Engineering at
  {Google}}.\hskip 1em plus 0.5em minus 0.4em\relax O'Reilly Media, 2020.

\bibitem{samuelson2002}
P.~Samuelson and S.~Scotchmer, ``The law and economics of reverse
  engineering,'' \emph{Yale Law Journal}, vol. 111, no.~7, pp. 1575--1663,
  2002.

\bibitem{zhai2026}
W.~Zhai, X.~Liu, Q.~Huang, R.~Qian, L.~Liu, Z.~Li, Z.~Wang, Z.~Huang, and
  D.~Dou, ``Nullify: Null-space activation steering for training-free {LLM}
  unlearning,'' arXiv:2610.10655, 2026.

\bibitem{moepc64}
S.~M. G{\"u}nther, ``{moepC64}, version 1.1,''
  \url{https://github.com/moepinet/mc64}, 2026.

\end{thebibliography}
\end{document}